\documentclass[showkeys, 11pt]{revtex4}
\usepackage{graphicx}
\usepackage{amsmath,amssymb}
\usepackage{tensor}
\usepackage{xcolor}   
\definecolor{brown}{rgb}{0.55,0.27,0.07} 

\begin{document}
	
	\title{ Superfluid-Inspired K-Essence Cosmology with a scalar potential}
	\author{ A. Khodam-Mohammadi \footnote{Email:khodam@basu.ac.ir}}
	\affiliation{Department
		of Physics, Faculty of Science, Bu-Ali Sina University, Hamedan
		65178, Iran} 
	
	\begin{abstract}
	
	The superfluid-inspired cosmological model within the framework of non-canonical $P(X)$ k-essence theory and study its effective scalar field dynamics in the presence of a scalar potential is investigated. Starting from a pure kinetic superfluid Lagrangian motivated by Berezhiani-Khoury, the model is extended by introducing a scalar potential capable of driving viable late time cosmic acceleration. The cosmological evolution is studied using a five-dimensional autonomous dynamical system written in terms of the dimensionless variables $(x_1,x_2,x_3,x_4, x_5)$ describing the kinetic contribution, potential contribution, normalized superfluid kinetic variable, radiation density parameter, and Hubble rate parameter respectively. After deriving the full autonomous equations, the associated Jacobian matrix is analyzed in detail. The phase space structure reveals that the radiation and matter dominated solutions are saddle (unstable) invariant solutions, and that the late time accelerating phase is an attracting quasi-de Sitter slow manifold of finite duration. It is shown that the inclusion of the scalar potential plays a crucial role in stabilizing the cosmological evolution and generating a late time quasi-de Sitter phase with $w_{eff}\simeq -1$. In contrast, the pure kinetic model without potential cannot produce an accelerating phase. For the specific numerically integrated trajectory with tuned initial potential fraction, we obtain the densities ratio $\Omega_{\phi}/\Omega_m \approx 3$ near $N=0$. Since no exact scaling fixed point exists for $\lambda \neq 0$, this is a transient feature of that trajectory, not a generic attractor prediction; it does not resolve the coincidence problem. This model is manifestly non-phantom and consistent with the general no-go theorem for single ghost free scalar fields. We further investigate perturbative stability and demonstrate that the effective sound speed remains positive in the interior of the physical domain $X>\mu$, ensuring the absence of ghost and gradient instabilities. Numerical phase space trajectories confirm the attraction toward the quasi-de Sitter slow manifold for a range of initial kinetic conditions. These results indicate that superfluid-inspired k-essence cosmology provides a dynamically rich framework for dark sector phenomenology.
	\end{abstract}
	

\maketitle

\newpage
\section{Introduction}

Understanding the physical origin of cosmic acceleration remains one of the central problems of modern cosmology. Observations of Type Ia supernovae, baryon acoustic oscillations (BAO), cosmic microwave background (CMB) anisotropies, and large scale structure collectively indicate that the Universe is currently undergoing accelerated expansion \cite{SupernovaSearchTeam:1998fmf,Perlmutter1999,Planck:2018vyg,DESI:2024mwx,DESI:2024hhd}. Within the standard cosmological paradigm, this acceleration is usually attributed to a cosmological constant $\Lambda$. Although the $\Lambda$CDM model successfully explains a wide range of observations, it suffers from important theoretical difficulties including the cosmological constant problem and the cosmic coincidence problem \cite{Weinberg:1988cp,Padmanabhan:2002ji,Copeland:2006wr}.

These challenges have motivated extensive investigation of dynamical dark energy (DE) models. Among the most widely studied possibilities are quintessence \cite{Wetterich:1987fm,Ratra:1987rm,Caldwell:1997ii}, k-essence \cite{Armendariz-Picon:2000ulo,Chiba:1999ka,Garriga:1999vw, dePutter:2007ny}, phantom cosmology \cite{Caldwell:1999ew}, and generalized scalar field effective theories \cite{DeFelice:2010aj,Kobayashi:2011nu}. In such models, cosmic acceleration arises dynamically from scalar field evolution rather than from a strict cosmological constant \cite{Moreno:2025wki}.

A particularly interesting class of theories is provided by non-canonical scalar field cosmology, where the Lagrangian depends nonlinearly on the kinetic term through a generalized pressure functional $P(X,\phi)$, with
\begin{equation}
X=-\frac12 g^{\mu\nu}\partial_\mu\phi\partial_\nu\phi.
\end{equation}
These theories naturally appear in effective field theory descriptions of fluids, superfluids, condensed matter analogues, and low energy scalar dynamics \cite{Garriga:1999vw,Scherrer:2004au,Armendariz-Picon:2000ulo}. The corresponding cosmological dynamics can differ significantly from canonical quintessence because both the equation of state (EoS) and the sound speed become dynamical quantities determined by the kinetic structure of the theory.

Recently, superfluid-inspired dark sector models have attracted growing attention \cite{Berezhiani:2015bqa,Khoury:2016ehj,Hui:2016ltb,Famaey:2011kh}. In these scenarios, the dark sector is interpreted as an effective coherent medium possessing collective behavior analogous to condensed matter superfluids. Although a fully microscopic relativistic quantum superfluid description has not yet been established cosmologically, the effective field theory approach provides a useful phenomenological framework capable of generating rich cosmological behavior.

Independently, the dark matter (DM) problem continues to motivate microscopic model building beyond weakly interacting massive particles \cite{Kauffmann:1993umz,Walsh:2008qn,Boylan-Kolchin:2011qkt,Lovell:2010ap,Milgrom:1983ca}. A compelling recent idea is that DM may form a macroscopic quantum state a Bose-Einstein condensate (BEC) or superfluid in astrophysical environments. Superfluid DM (SFDM) models can reconcile the successes of collisionless cold-DM (CDM) on cosmological scales with the empirical successes of Modified Newtonian Dynamics (MOND) at galactic scales: within galaxies the dark component condenses into a superfluid whose phonon excitations mediate a MOND-like force on baryons, while at cosmological scales the model behaves as conventional DM \cite{Berezhiani:2015bqa,Khoury:2016ehj}. The superfluid picture endows the dark sector with microphysical parameters (particle mass $m$, self-interaction strength or scattering length $a_s$, chemical potential $\mu$, condensate fraction $n_c$, sound speed $c_s$, healing length $\xi$) that determine both background expansion and structure formation properties \cite{Khoury:2021tvy,Chavanis:2011zi,Berezhiani:2025maf}.

Beyond explaining galactic rotation curves, superfluid frameworks have been generalized to describe more unified dark sectors in which a single underlying medium yields both clustering DM-like and accelerating DE-like behavior, either via multiple components (condensate + excitations) or via a relativistic effective action for the phonon/phase field with nontrivial vacuum energy \cite{Ferreira:2018wup}. The rich condensed matter phenomenology phase transitions, temperature dependence of the condensate fraction, quantum pressure and soliton core formation provides natural mechanisms to interpolate between dust like and vacuum like equations of state, and to improve small-scale problems (cores vs cusps, missing satellites) that challenge standard CDM \cite{Chavanis:2011zi,Velten:2011ab}.

In the Berezhiani-Khoury framework, the low energy effective phonon action leads to a nontrivial pressure functional of the form \cite{Berezhiani:2015bqa,Khoury:2016ehj}
\begin{equation}
P(X)\propto (X-\mu)^{3/2},
\end{equation}
where $\mu$ acts as an effective chemical potential scale. Such models possess several attractive properties including dynamically evolving sound speed, nontrivial clustering behavior, and the possibility of interpolating between DM-like and DE-like cosmological evolution.

The primary purpose of the present work is to investigate the cosmological dynamics of a superfluid-inspired $P(X)$ model within the framework of k-essence cosmology and autonomous dynamical systems. In particular, we study how the inclusion of a scalar potential modifies the cosmological phase space and stabilizes late time accelerated solutions. It will be shown that purely kinetic superfluid cosmology without potential cannot produce an accelerating phase, since $w_{eff}\geq0$ without the potential. Introducing an appropriate exponential scalar potential with constant potential slope parameter $\lambda$ allows a late time quasi-de Sitter accelerating phase.

The present model belongs to the general $P(X,\phi)$ k-essence / k-inflation class \cite{Armendariz-Picon:1999hyi, Armendariz-Picon:2000nqq, Tsyba:2010ji}. Its purely kinetic limit is closely related to purely kinetic k-essence as unified dark matter, extended tachyon \cite{Sen:2002nu, Padmanabhan:2002cp, Chimento:2003ta} / Chaplygin models, and dilatonic ghost condensate\cite{Giannakis:2005kr, Arkani-Hamed:2003pdi}. Perturbative stability is discussed in the EFT / generalized-dark-matter language, and the non-phantom character follows the single-field no-go result. The broader Horndeski / kinetic-braiding / Galileon framework could provide a UV completion, which we do not discuss here. The new element of the present work is the inclusion of an exponential potential in the Berezhiani-Khoury kinetic function and the analysis of the resulting five-dimensional autonomous system.

Dynamical system analysis have been widely employed in modern cosmology to investigate the asymptotic behavior of scalar field DE models, including quintessence, $k$-essence, and generalized fluid scenarios \cite{Amendola:2015ksp}. Previous studies have demonstrated that cosmological phase space analysis can naturally lead to radiation dominated, matter dominated, scaling, and late time accelerated solutions, depending on the structure of the scalar potential and the kinetic sector \cite{Copeland:1997et,Copeland:2006wr,Bahamonde:2017ize}. In many models, the existence and stability of scaling attractors play an important role in addressing the coincidence problem and explaining the transition from matter domination to cosmic acceleration. The stability properties of such cosmological solutions are commonly investigated through the Jacobian matrix formalism and eigenvalue analysis around the corresponding critical points.

Perturbative and sound-speed stability analyses have also been extensively studied in generalized scalar field theories and non-canonical cosmological models \cite{Garriga:1999vw,DeFelice:2010aj,Babichev:2007dw}. These investigations have shown that viable cosmological scenarios must avoid both ghost and gradient instabilities while remaining consistent with large scale structure formation and late time accelerated expansion. In several classes of $k$-essence and superfluid-inspired models, the effective sound speed may dynamically interpolate between clustering behavior at early times and smooth DE evolution at late times. Furthermore, recent observational developments from DESI, Planck, and large scale structure surveys have significantly strengthened the motivation for studying dynamical DE scenarios and their cosmological signatures beyond the standard $\Lambda$CDM framework \cite{Planck:2018vyg,DESI:2024hhd,DESI:2024mwx}.

The k-essence cosmology has been proposed to alleviate current cosmological tensions such as $H_0$ and $\sigma_8$ simultaneously \cite{HosseiniMansoori:2024pdq}. In fact, any model that modifies the late time distance redshift relation under evolving the EoS parameter, may influence the inferred value of the Hubble constant obtained from low redshift observations and may alleviate tensions of $H_0$ and $\sigma_8$ \cite{Efstathiou:2024xcq,Malekjani:2024bgi,Li:2024qus,DESI:2024mwx}. We make no claim about these tensions in the present work.

Throughout this paper, the reduced Planck mass units in which $8\pi G=c=\hbar=1$ is used. The paper is organized as follows. In Sec.~\ref{sec:PX} a brief review on the superfluid-inspired $P(X)$ framework and the introduction of the scalar potential extension are given. In Sec.~\ref{sec:dynamical}, we derive the five-dimensional autonomous dynamical system and analyze its invariant solutions and the quasi-de Sitter regime. In Sec.~\ref{sec:perturbations}, the perturbative stability and sound-speed evolution is investigated. In Sec.~\ref{sec:observations} illustrative background quantities are discussed and finally, Sec.~\ref{sec:conclusion}, summarizes the main results and future directions. 

\section{Superfluid-Inspired k-Essence Cosmology}
\label{sec:PX}

A non-canonical scalar field model with matter contribution described by the action \cite{Amendola:1999er}
\begin{equation}
S=
\int d^4x\sqrt{-g}
\left[
\frac{1}{2}R
+
P(X)
-
V(\phi)
\right]+S_M,
\label{action}
\end{equation}
where
\begin{equation}
X=
-\frac12 g^{\mu\nu}\partial_\mu\phi\partial_\nu\phi
\end{equation}
denotes the kinetic variable. Motivated by superfluid-inspired effective field theories, the kinetic structure \cite{Ferreira:2018wup,Berezhiani:2025maf} is given by
\begin{equation}
P(X)=\alpha(X-\mu)^{3/2},
\label{PXmodel}
\end{equation}
where $\mu$ represents an effective chemical-potential scale with dimension $[H]^2$ and $\alpha$ is a normalization parameter with dimension $[ \mu ]^{-1/2}$ in Planck reduced mass unit ($8\pi G=1$). The scalar field $\phi$ appearing in the kinetic sector, $X=1/2\dot{\phi}^2$, and the potential sector is $V(\phi)$. The kinetic and potential sectors therefore jointly govern the cosmological evolution. \\
In a flat FLRW framework, after varying the action (\ref{action}), with respect to $\phi$, the following field equation is obtained 
\begin{equation}
(P_{,X}+2 X P_{,XX}) \ddot{\phi}+3H P_{,X} \dot{\phi}+V_{,\phi}=0,
\end{equation} 
and by varying with respect to metric $g_{\mu \nu}$, one finds
\begin{eqnarray}
H^2&=&\frac13 \rho \\
\dot{H}&=&-\frac12 (\rho+p),
\end{eqnarray}
where $\rho=\rho_{\phi}+\rho_m+\rho_r$ is total energy density and pressure $p=p_{\phi}+p_m+p_r$  of three separately conserved perfect fluid components.

The pressure and energy density of scalar field is obtained as
\begin{align}
p_\phi
&=p_k-V(\phi)=
P(X)-V(\phi),
\\
\rho_\phi
&=\rho_k+V(\phi)=
2X P_{,X}-P(X)+V(\phi).
\end{align}
where $\rho_k$ and $p_k$ are only kinetic sector of energy density and pressure.

For the superfluid-inspired kinetic function,
\begin{equation}
P_{,X}=
\frac32\alpha(X-\mu)^{1/2},
\end{equation}
and therefore
\begin{equation}
\rho_\phi
=
\alpha(X-\mu)^{1/2}(2X+\mu)
+
V(\phi).
\end{equation}

The equation of state for kinetic sector and scalar field become
\begin{eqnarray}
w_k&=&\frac{P(X)}{2X P_{,X}-P(X)}
=\frac{X-\mu}{2X+\mu},
\label{wk} \\
w_{\phi}&=&\frac{p_{\phi}}{\rho_{\phi}}.
\end{eqnarray}
The effective sound speed is
\begin{equation}
c_s^2
=\frac{dP}{d\rho_{k}}=
\frac{P_{,X}}{P_{,X}+2XP_{,XX}},\label{sounspeed1}
\end{equation}
which yields
\begin{equation}
c_s^2
=
\frac{X-\mu}{2X-\mu}.
\label{css}
\end{equation}

The positivity of $c_s^2$ requires
\begin{equation}
X>\mu,
\end{equation}
which also guarantees real (non-complex) values of $\rho_{\phi},~p_{\phi},~P_{,X}$

For $X>\mu$ both the no-ghost and the gradient stability conditions hold (Sec.~\ref{sec:perturbations}); the boundary $X\to\mu^{+}$ is degenerate and is discussed there.

At following, it is worth considering an exponential type potential
\begin{equation}
V(\phi)
=
V_0 e^{-\lambda\phi},
\label{potential}
\end{equation}
with a dimensionless small slope parameter $\lambda$.\\  
The potential $V(\phi)$ in Eq.~(\ref{potential}) is introduced as a phenomenological extension of the Berezhiani-Khoury kinetic sector, Eq.~(\ref{PXmodel}), and is not itself derived from the microscopic superfluid action. We do not claim that $V(\phi)$ has a microscopic superfluid origin; rather, the present model should be understood as combining a superfluid kinetic sector with an independently standard scalar potential.

\section{Autonomous Dynamical System}
\label{sec:dynamical}

To investigate the cosmological evolution, we formulate the system as an autonomous dynamical system. The dynamical systems approach provides a powerful method for studying asymptotic cosmological behavior, attractor solutions, and stability properties in scalar field cosmology \cite{Copeland:1997et,Ferreira:1997hj,Bahamonde:2017ize, Holden:1999hm}.

Unlike standard canonical quintessence, the present superfluid-inspired k-essence model contains a nontrivial kinetic structure together with a scalar potential \cite{Tsujikawa:2013fta}. The cosmological evolution is therefore governed simultaneously by the kinetic sector, potential sector, radiation component, and the evolution of the dimensionless superfluid variable.

Introduce the dimensionless variables
\begin{align}
x_1
&=
\frac{\rho_k}{3H^2},
\\
x_2
&=
\frac{V(\phi)}{3H^2},
\\
x_3
&=
\frac{X}{\mu},
\\
x_4
&=
\Omega_r
=
\frac{\rho_r}{3H^2},
\end{align}
where
\begin{equation}
\rho_k
=
2XP_{,X}-P(X)
=
\alpha(X-\mu)^{1/2}(2X+\mu)
\end{equation}
represents the kinetic contribution of the scalar field.

The total scalar field density parameter becomes
\begin{equation}
\Omega_\phi=x_1+x_2,
\end{equation}
while the matter density parameter is
\begin{equation}
\Omega_m
=
1-x_1-x_2-x_4.
\end{equation}
The kinetic-sector EoS is
\begin{equation}
w_k
=
\frac{x_3-1}{2x_3+1},
\label{wkphase}
\end{equation}
and the scalar field EoS becomes
\begin{equation}
w_\phi
=
\frac{w_k x_1-x_2}{x_1+x_2}.
\end{equation}
The effective total EoS is 
\begin{equation}
w_{eff}
=\frac{p}{\rho}=-1-\frac{2}{3} \frac{\dot{H}}{H^2}=
w_k x_1-x_2+\frac13 x_4,
\label{weff}
\end{equation}
and the cosmic acceleration occurs whenever
\begin{equation}
w_{eff}<-\frac13.
\end{equation}

Using the number of e-folds $N=\ln a$ where $dN=H dt$, 
the cosmological evolution can therefore be written as the following dynamical system of equations:
\begin{align}
x_1'=\frac{dx_1}{dN}
&=3 x_1(w_{eff}-w_k)+\lambda x_2 \phi' , \\
x_2'=\frac{dx_2}{dN}
&=
3 x_2(1+w_{eff})-\lambda x_2 \phi',
\\
x_3'=\frac{dx_3}{dN}
&=
-\frac{6 x_3(x_3-1)}{2x_3-1}+\frac{2 \lambda x_2 H \sqrt{2 x_3(x_3-1)}}{\alpha \mu (2x_3-1)},
\\
x_4'=\frac{dx_4}{dN}
&=
 x_4(3 w_{eff}-1),
\end{align}
where $H$ is the Hubble parameter and from the relation between $\dot{\phi}$, $X$ and $x_3$, we find $\phi'=\sqrt{2 \mu x_3}/H$. In order to have a closed autonomous system,  must define a new dimensionless parameter $x_5=H^2/\mu$. By this definition, the complete autonomous system is given by:
\begin{align}
x_1'&=3 x_1(w_{eff}-w_k)+\lambda x_2 \sqrt{\frac{2 x_3}{x_5}} , \label{x1prime} \\
x_2'&=
2\ \epsilon\ x_2-\lambda x_2 \sqrt{\frac{2 x_3}{x_5}},
\label{x2prime}
\\
x_3'&=
-\frac{6 x_3(x_3-1)}{2x_3-1}+\frac{2 \lambda x_2 \sqrt{2 x_5 x_3(x_3-1)}}{\beta (2x_3-1)},
\label{x3prime}\\
x_4'&=
 x_4(3 w_{eff}-1),
\label{x4prime}
\\
x_5'&=-2\ \epsilon\ x_5,
\label{x5prime}
\end{align}
where dimensionless parameter $\beta=\alpha \sqrt{\mu}$ and
\begin{equation}
\epsilon
=
-\frac{\dot{H}}{H^2}
=
\frac32(1+w_{eff}).
\end{equation}

From Eq. (\ref{x5prime}), we see $x_5'\le 0$
which reveals $x_5=H^2/\mu$ is monotonically decreasing from a
large value deep in radiation domination toward smaller values at late times,
and for $\lambda\neq0$ it keeps decreasing, since $w_{eff}=-1$ is never reached exactly.

The closed 5-D dynamical system \ref{x1prime}-\ref{x5prime}, admits no regular exact fixed point at finite $x_5>0$ with $x_2 \neq 0$ for $\lambda \neq 0$. Indeed $x_5'=0$ at finite $x_5$ requires $\epsilon=0$, i.e. $w_{eff}=-1$. In fact from $x_2'=0$ with $x_2 \neq 0$ would then require $\lambda \sqrt{2x_3/x_5}=0$, which is impossible. We therefore distinguish: (i) equilibria of the full 5D vector field, (ii) exact fixed points $R_{blue}$, $M_{blue}$ of the reduced 4D subsystem $(x_1,x_2,x_3,x_4)$, at frozen $x_5$ with $x_5(N)$ a monotonic clock $x_5'<0$, and (iii) the future quasi-attractor (an attracting slow manifold), with D denoting its point of $\min|w_{eff}+1|$ along the tracking solution. R and M satisfy $x_1'=x_2'=x_3'=x_4'=0$ for arbitrary $x_5$ with $x_5'=-4x_5$, $-3x_5$ respectively, so they are invariant curves of the full system (exact radiation-only and matter-only solutions), not equilibria. Their transverse stability follows from the $4\times4$ reduced Jacobian, the eigenvalue along the flow ($-4$ for $R$, $-3$ for $M$) carrying no stability information. $D$ with $w_{eff}=-0.9964$ is not an equilibrium: it is a point on the attracting quasi-de Sitter slow manifold of Sec.~\ref{numeric}, along which $\epsilon\simeq\lambda/\sqrt{2x_5}$ and $x_5$ slowly decreases.

\subsection{Invariant Solutions and Quasi-de Sitter Point} \label{critpoint}

The radiation and matter solutions are exact fixed points of the 4-D subsystem with frozen $x_5$, so that they satisfy 
\begin{equation}
x_1'=0,
\qquad
x_2'=0,
\qquad
x_3'=0,
\qquad
x_4'=0.
\end{equation}

The physically relevant solutions are summarized below.

\begin{table}[h]
\centering
\caption{Radiation ($R$) and matter ($M$) solutions, fixed points of the autonomous 4-D subsystem with frozen $x_5$, and the quasi-de Sitter point $D$ (not a fixed point)}
\begin{tabular}{cccccccc}
\toprule
Point & $x_1$ & $x_2$ & $x_3$ & $x_4$ & $x_5$ & $w_{eff}$ & Epoch-Point \\ 
\hline
$R$ &
0 &
0 &
1 &
1 &
$x_{5R}$ &
$\frac13$ &
Radiation
\\
\hline
$M$ &
0 &
0 &
1 &
0 &
$x_{5M}$ &
0 &
Matter 
\\
\hline
$D$ &
$x_{1D}$ &
$x_{2D}$ &
$\simeq1$ &
$x_{4D}$ &
$x_{5D}$ &
$\simeq -1$ &
Quasi-de Sitter 
\\
\hline
\end{tabular}
\label{criticaltable}
\end{table}
Several points regarding Table 1 are worth noting. First of all, at the coordinates of '$R$' and '$M$' the value is $x_3=1$, and at '$D$' it is $x_3-1\simeq4\times10^{-9}$. This is, of course, the boundary value for the physical condition on $x_3\geq 1$, which in this case (for $R$ and $M$) the kinetic energy
density $\rho_k=0$. Secondly, The radiation and matter points $R$ and $M$ are exact fixed points of the reduced $(x_1,x_2,x_3,x_4)$ sub-dynamics for \emph{arbitrary} $x_5$, where $x_5$ should be calculated numerically from the dynamics of Hubble rate. Third, the
point $D$ is qualitatively different: there is not any exact mathematically fixed point of full 5-D autonomous system, regarded $x_2=1$ for $\lambda \neq 0$. Therefore the coordinate of this point $(x_{1D},x_{2D},1,x_{4D},x_{5D})$ must be calculated numerically by considering $w_{eff}\rightarrow -1$, along the tracking trajectory. At this point the value of $x_2$ become maximizes close to unity and $x_1$ close to zero. Fourth, there is not any scaling point in this full 5-D system and fifth it is notably that  Eq.(\ref{x3prime}) contains $\sqrt{x_3-1}$, whose derivative diverges as
$x_3\to1^+$. This make singular the Jacobian $\partial x_3'/\partial x_3$ at the points of interest. This is a coordinate artifact of the
variable $x_3$ near this boundary, not a genuine physical instability. This problem can be removed by the substitution $u=\sqrt{x_3-1}$.

\subsection{Jacobian Matrix and Stability analysis}\label{Jacoobian}
To study the stability properties of the critical points, we linearize the autonomous system around each fixed point.

Defining
\begin{equation}
\mathbf{X}
=
(x_1,x_2,x_3,x_4,x_5),
\end{equation}
the perturbations satisfy
\begin{equation}
\delta\mathbf{X}'
=
J
\delta\mathbf{X},
\end{equation}
where the Jacobian matrix is
\begin{equation}
J_{ij}
=
\left.
\frac{\partial x'_i}{\partial x_j}
\right|_{\rm critical}.
\end{equation}
As it was noticed, in order to avoid any divergency in Jacobian matrix, that is arisen from $x_3=1$ in all three fixed points, a changed variable $u=\sqrt{x_3-1}$ is defined (so that $x_3=1+u^2$ and Eq.~(\ref{x3prime}) becomes $u^{\prime}=-\frac{3x_3u}{2x_3-1}+\frac{\lambda x_2\sqrt{2x_5x_3}}{\beta(2x_3-1)}$, and the third row and column of $J$ refer to $u$). Therefore the non-divergent Jacobian matrix at $u=0,\ (x_3=1)$, is obtained as
\\
\\
$J = \begin{bmatrix} 
  -3 \tilde{x_2}+\tilde{x_4} & \frac{\sqrt{2} \lambda}
  {\sqrt{\tilde{x_5}}} -3\tilde{x_1} & 0 & \tilde{x_1} & \frac{-\sqrt{2} \lambda \tilde{x_2}}{2 \tilde{x_5}^{3/2}} \\ 0 & \frac{-\sqrt{2} \lambda}{\sqrt{\tilde{x_5}}} -6 \tilde{x_2}+\tilde{x_4}+3 & 0 & \tilde{x_2} & \frac{\sqrt{2} \lambda \tilde{x_2}}{2 \tilde{x_5}^{3/2}} \\0 & \frac{\lambda \sqrt{2 \tilde{x_5}}}{\beta} & -3 & 0 & \frac{\sqrt{2} \lambda \tilde{x_2}}{2 \beta \sqrt{\tilde{x_5}}} \\ 0 & -3 \tilde{x_4} & 0 & -3 \tilde{x_2}+2 \tilde{x_4}-1 & 0 \\ 0 & 3 \tilde{x_5} & 0 & -\tilde{x_5} & 3 \tilde{x_2}- \tilde{x_4}-3  
\end{bmatrix}$
\\
In above matrix, we must insert fixed points coordinates instead
of ($\tilde{x_1},\ \tilde{x_2},\ \tilde{x_4},\ \tilde{x_5}$). A quick view at the above Jacobian matrix reveals that $-3$ is an eigenvalue for all three points. So this direction never destabilizes any of the three critical points, and the stability character of $R$ and $M$ is determined by the remaining four eigenvalues discussed below, except the one along the flow ($-4$ for $R$, $-3$ for $M$), which carries no stability information. For $D$ see below.
\\
To determine the eigenvalues of the Jacobian matrix, the coordinates of each critical points must first be substituted into the matrix. As noted in Sec. \ref{critpoint}, for points $R$ and $M$, all coordinates except the $x_5$ were determined algebraically, whereas for point $D$, only $x_3$ was precisely determined. The remaining coordinates can only be found numerically. Therefore, at this stage, we first address the numerical calculation of the non determined coordinates so at the following obtain all the eigenvalues numerically.
\\
\subsection{Numerical Solution}\label{numeric}
To illustrate the cosmological evolution, we numerically integrate the autonomous system using the initial conditions
\begin{equation}
x_1=10^{-7},
\qquad
x_2=1.2\times10^{-12},
\qquad
x_3=1.3,
\qquad
x_4=0.99,
\qquad
x_5=1.5\times10^{10}
\end{equation}
at $N_i=-8$ together with $\lambda=0.001$ and $\beta=1$. Regarding the selection of this set of initial values and constants, the following points can be noted. The constant value $\beta$ is normalized to one, so that $\alpha=1/\sqrt{\mu}$ and the other constant $\lambda$ is chosen small, so that the quasi-de Sitter phase lasts for a long time. The value $N_i=-8$ is chosen in radiation dominated era 'early universe', where $\Omega_r\mathrel{\simeq} 1(=0.99)$. With this choice radiation-matter equality occurs at $z\simeq29$ and $\Omega_{r0}\simeq8\times10^{-3}$, so the initial radiation content is not calibrated to the observed one. The value $x_3$ is chosen approximately arbitrary by considering the early universe and also the evident of present day values of $\Omega_m \mathrel{\simeq} 0.24-0.3$ and $\Omega_{\phi}\mathrel{\simeq} 0.65-0.75$. The definitions of $x_1$, $x_3$ and $x_5$ imply the constraint $x_1=\beta\sqrt{x_3-1}\,(2x_3+1)/(3x_5)$, which is preserved by the flow. The value $x_1(N_i)=10^{-7}$ does not satisfy it (the consistent value is $4.4\times10^{-11}$), but both give the same results at the quoted precision. Deviations from the constraint evolve with the exponents $+1$ ($R$), $0$ ($M$) and $\simeq-3$ ($D$), which are among the eigenvalues quoted below. The initial value
$x_2(N_i)=1.2\times10^{-12}$ is likewise fixed rather than free. It is the parameter that controls the 'when' the transition to scalar field domination occurs (the exponential-potential slope $\lambda$ has comparatively little effect on the timing of this transition), and it is tuned so that the resulting $\Omega_\phi/\Omega_m$ ratio takes an order-unity value near $N=0$, so that the cosmic coincidence does not fail. Determining the initial conditions for $x_5$ is the most interesting and precise part. Since $x_5=H^2/\mu$, taking $\mu$ of order the present day Hubble scale fixes $x_5(N_i)$ through the
standard radiation and matter dominated evolution,
$x_5(N)\simeq\Omega_{r0}e^{-4N}+\Omega_{m0}e^{-3N}$. This gives $x_5(N_i)\approx 1.5\times10^{10}$ for $N_i=-8$. In the numerical solution, however, $x_5(N=0)\simeq0.024$, i.e. $\mu\simeq40\,H^2(N=0)$, so this estimate is only used to set the initial value.

\begin{itemize}

\item \textbf{Radiation Dominated Epoch:}

For the radiation solution, taken as a fixed point of the subsystem with frozen $x_5$,
\begin{equation}
R:(x_1,x_2,x_3,x_4,x_5 )=(0,0,1,1,2.8\times 10^8),
\end{equation}
the eigenvalues are obtained
\begin{equation}
\xi_R=
(-4,1,-3,1,4),
\end{equation}
occurs at $N_R=-7$ and $w_{eff}=1/3$. The eigenvalue $-4$ belongs to the direction along the flow ($x_5^{\prime}=-4x_5$); the transverse exponents are $(-3,1,1,4)$ and do not depend on the chosen $N_R$.
The presence of positive eigenvalues indicates instability (saddle). Cosmological trajectories therefore naturally evolve away from the radiation era.

\item \textbf{Matter Dominated Epoch:}

For the matter solution, taken as a fixed point of the subsystem with frozen $x_5$,
\begin{equation}
M:(0,0,1,0,0.468),
\end{equation}
the eigenvalues are obtained
\begin{equation}
\xi_M=
(-3,0,-3,3,-1),
\end{equation}
where it occurs at $N_M=-1.4$ and $w_{eff}=0$. The eigenvalue $-3$ belongs to the direction along the flow ($x_5^{\prime}=-3x_5$); the transverse exponents are $(-3,-1,0,3)$.
The existence of a positive eigenvalue, implies an unstable saddle. This behavior is physically desirable because the universe should spend a finite time near matter domination before evolving toward acceleration.

\item \textbf {Future quasi-de Sitter :}

In this point,
\begin{equation}
D:(3.58\times10^{-3},0.9964,1+3.8\times10^{-9},6\times10^{-9},1.73\times10^{-2}),
\end{equation}
and the corresponding eigenvalues are obtained
\begin{equation}
\xi_D=
(-3,-0.0054,-3,-3,-4),
\end{equation}
where it occurs at $N_D=3.6$ and $w_{eff}=-0.9964$.
At $D$ the flow does not vanish ($|x_5'/x_5|\simeq0.011$), so these eigenvalues alone do not establish stability. The eigenvalue $-0.0054$ equals $-\epsilon$ and is not a stability exponent, while the others are the fast exponents of the $\lambda=0$ de Sitter line $(0,1,1,0,x_5)$, whose eigenvalues are $(0,-3,-3,-3,-4)$, the zero one being along the line. For small $\lambda$ the only slow variable is $x_5$ ($x_5'=-2\epsilon x_5=O(\lambda)$), and for $\lambda/\sqrt{x_5}\ll1$ there is an attracting slow manifold close to this line, on which, to leading order,
\begin{equation}
\begin{aligned}
x_1&\simeq\frac{\sqrt2\,\lambda}{3\sqrt{x_5}},\qquad
x_3-1\simeq\frac{2\lambda^2x_2^2\,x_5}{9\beta^2},\\
\epsilon&\simeq\frac{\lambda}{\sqrt{2x_5}},\qquad
x_4\simeq0,\qquad x_2\simeq1-x_1,
\end{aligned}
\label{slowman}
\end{equation}
and the drift along it is $d\sqrt{x_5}/dN\simeq-\lambda/\sqrt2$. The manifold attracts but contains no equilibrium: $x_5$ keeps decreasing and the approximation fails when $x_5\sim\lambda^2$, so the accelerating phase lasts
\begin{equation}
\Delta N\simeq\frac{\sqrt{2x_5}}{\lambda}
\label{DeltaN}
\end{equation}
e-folds. For $\lambda=0.001$, Eq.~(\ref{slowman}) gives $x_3-1=3.8\times10^{-9}$ and $x_1=3.58\times10^{-3}$ at $D$, in agreement with the numerical solution, and Eq.~(\ref{DeltaN}) gives $\Delta N\simeq186$ after $D$.
We emphasize 'quasi' because this point is not an exact mathematically de Sitter point and obtained by minimizing $w_{eff}\rightarrow -1$ along the tracking trajectory.   

This result is one of the most important conclusions of the present work. The scalar potential stabilizes the cosmological evolution and drives the Universe toward accelerated expansion with
\begin{equation}
w_{eff}\mathrel{\simeq} -1.
\end{equation}

Without the potential contribution, the pure kinetic superfluid model cannot produce an accelerated phase, since $w_{eff}\geq0$. These results are summarized In table \ref{eigenvalues}. 
\begin{table}[h]
\centering
\caption{Radiation ($R$) and matter ($M$) solutions and quasi-de Sitter point ($D$): stability analysis numerically of the autonomous system}
\begin{tabular}{ccccccccc}
\toprule
Point & $x_1$ & $x_2$ & $x_3$ & $x_4$ & $x_5$ & $N$ &  Stability & attractor \\ 
\hline
$R$ &
0 &
0 &
1 &
1 &
$2.8\times10^8$ &
$-7$ &
Saddle &
NO
\\
\hline
$M$ &
0 &
0 &
1 &
0 &
$0.468$ &
$-1.4$ &
Saddle &
NO
\\
\hline
$D$ &
$3.58\times10^{-3}$ &
$0.9964$ &
$1+3.8\times10^{-9}$ &
$6\times10^{-9}$ &
$1.73\times10^{-2}$ &
$3.61$ &
Slow manifold &
YES (finite duration)
\\
\hline
\end{tabular}
\label{eigenvalues}
\end{table}
\end{itemize}

The explored trajectories approach the quasi-de Sitter slow manifold, which is attracting but of finite duration ($\Delta N \sim 190$).
Physically, the scalar field potential dominates the cosmological evolution and drives a quasi-de Sitter phase. The inclusion of the potential term is crucial for obtaining this accelerating behavior. However, in the purely kinetic model, $w_{eff}\geq0$, so the system cannot accelerate and does not approach
\begin{equation}
w_{eff}\rightarrow -1.
\end{equation}

The exponential potential therefore plays a central role in stabilizing the late time cosmology and producing an accelerated expansion.

The complete dynamical evolution can therefore be summarized as
\begin{equation}
R
\quad\longrightarrow\quad
M
\quad\longrightarrow\quad
D.
\end{equation}

This sequence directly traces the cosmic evolution from an unstable radiation dominated era, through a transient saddle matter dominated epoch, and ultimately to a quasi-de Sitter accelerating phase of finite duration. This result demonstrates that the superfluid-inspired model can dynamically generate late time cosmic acceleration.

\begin{figure}[ht]
\centering
\includegraphics[width=0.78\textwidth]{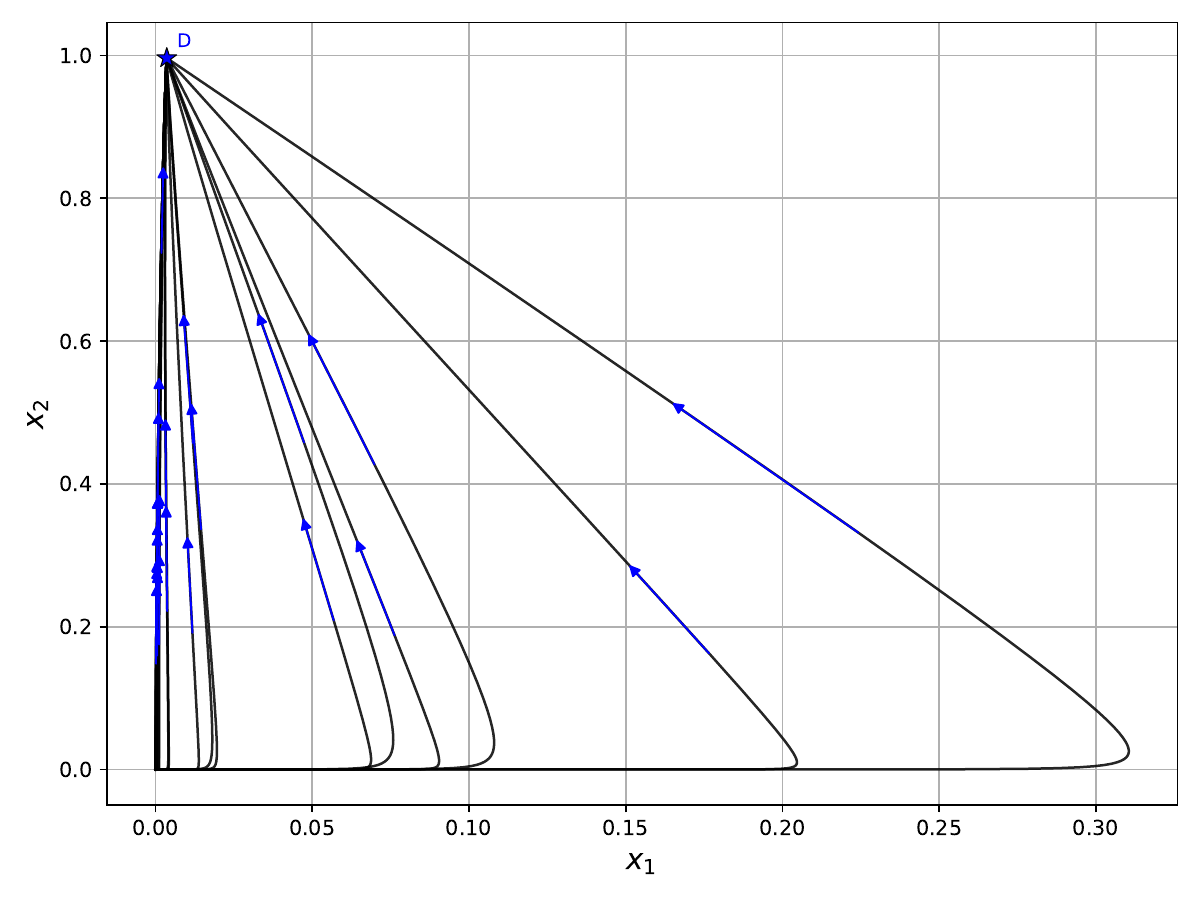}
\caption{
phase space trajectories of the superfluid-inspired $k$-essence cosmology in the $(x_1,x_2)$ plane for $\lambda=0.001$, $\beta=1$ and appropriate initial conditions $x_1=10^{-7},~x_2=1.2\times10^{-12},~x_3=1.3,~x_4=0.99,~x_5=1.5\times10^{10}$. Trajectories varied are $x_1(Ni)=1\times10^{-8} - 1\times10^{-5}$ and $x_3(Ni)=1.1 - 2.0$ at fixed $x_2(Ni)=1.2\times10^{-12},~ \lambda=0.001,~ \beta=1$. No scan over $x_2(Ni)$ or ($\lambda,~\beta$) is implied. Trajectories converge toward the quasi-de Sitter slow manifold, marked by an asterisk, near $(\sim0,\sim1)$. The trajectories first pass through radiation and matter dominated regimes before transitioning to the late time quasi-de Sitter phase 'D'.}

\label{fig:phase_space_final}
\end{figure}

Figure~\ref{fig:phase_space_final} shows representative phase space trajectories projected onto the $(x_1,x_2)$ plane for different initial conditions. The figure illustrates the convergence of the trajectories toward the quasi-de Sitter slow manifold.

Such behavior shows radiation and matter dominated epochs followed by late time cosmic acceleration generated by the superfluid-inspired $k$-essence dynamics.

\subsection{Coincidence Problem} \label{sec.coincidence}
\begin{figure}[ht]
\centering
\includegraphics[width=0.78\textwidth]{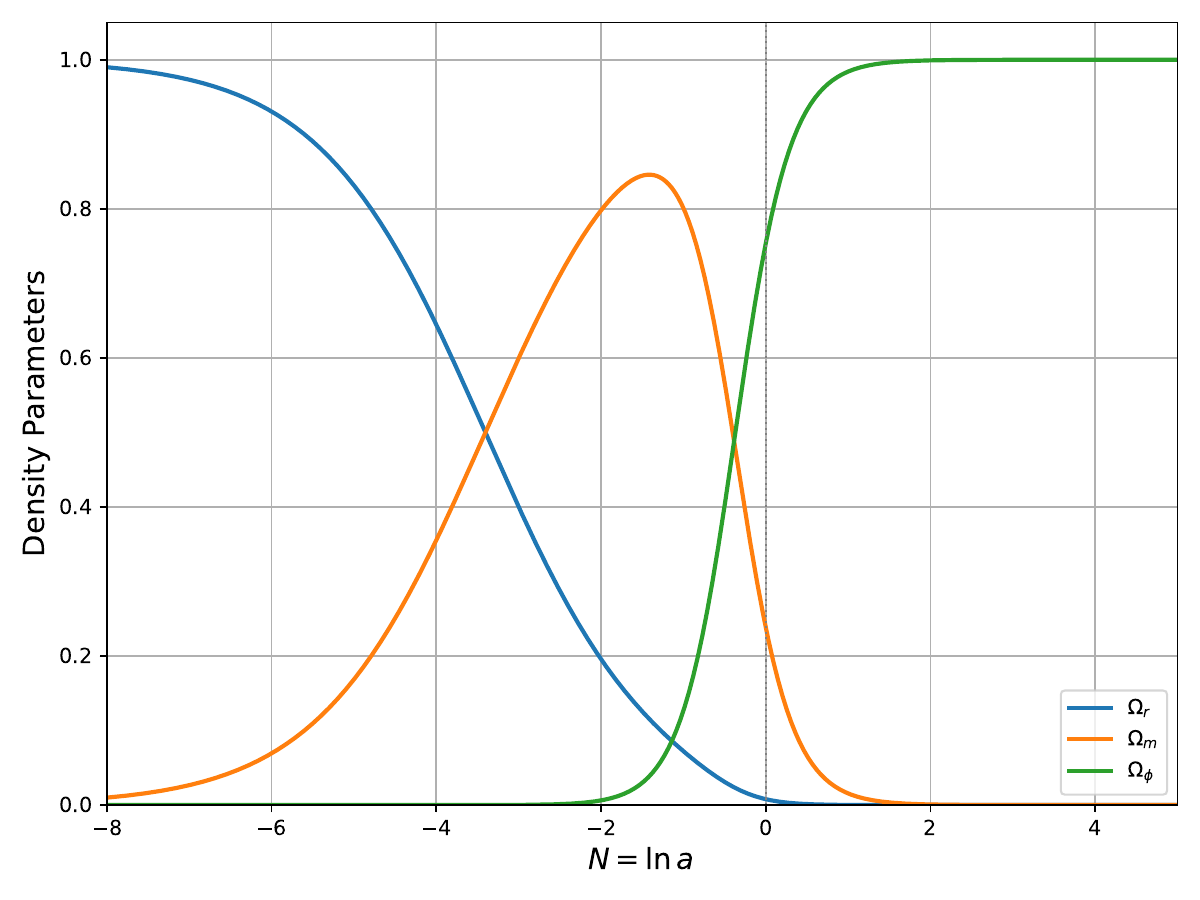}
\caption{
Evolution of the density parameters $\Omega_r$, $\Omega_m$, and $\Omega_\phi$ as function of the e-folding number $N=\ln a$ for $\lambda=0.001$, $\beta=1$ and appropriate initial conditions $x_1=10^{-7},~x_2=1.2\times10^{-12},~x_3=1.3,~x_4=0.99,~x_5=1.5\times10^{10}$. Radiation dominates at early times, matter dominate at intermediate epochs, and the scalar field dominates at late times. The ratio $\Omega_\phi/\Omega_m$ passes from 0.1 to 10 in about 1.5 e-folds.
}
\label{fig:coincidence_final}
\end{figure}

\begin{figure}[ht]
\centering
\includegraphics[width=0.78\textwidth]{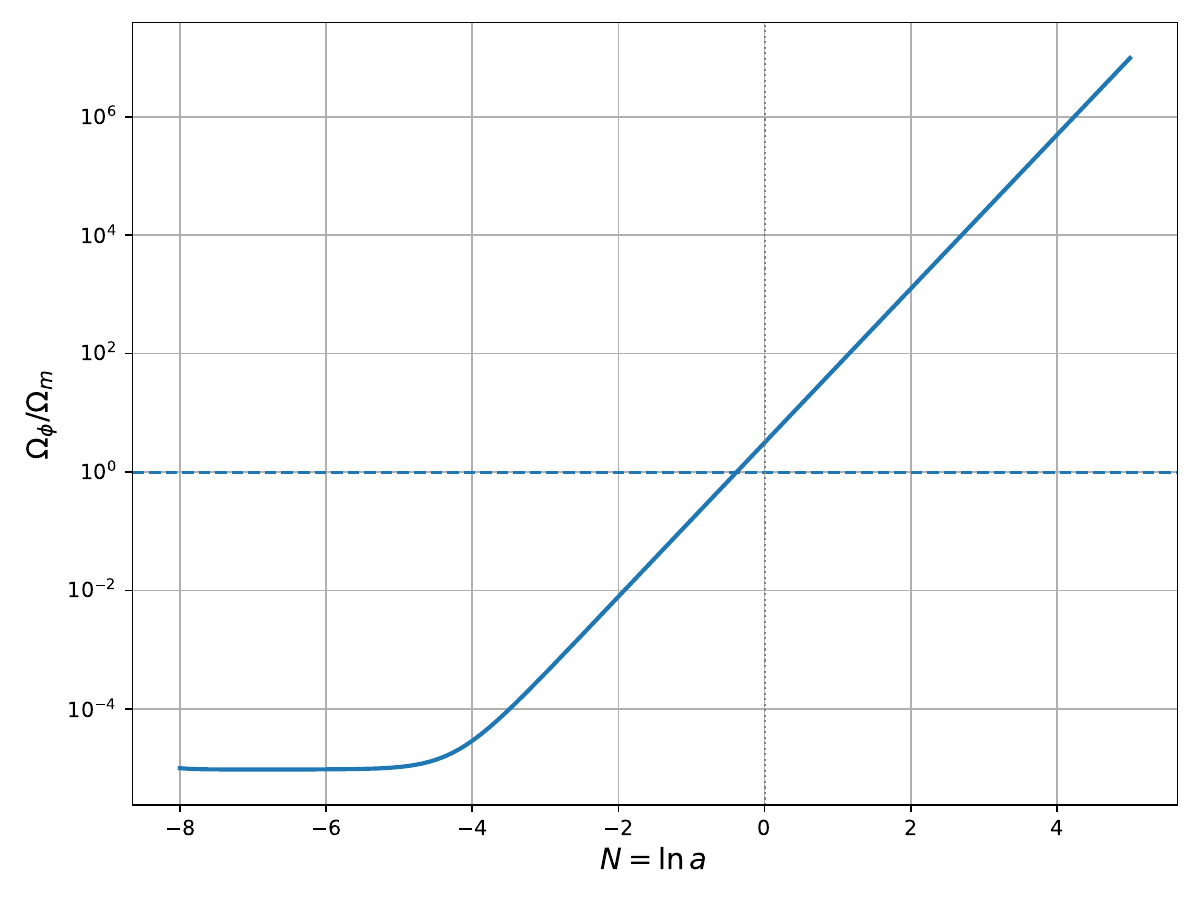}
\caption{
Evolution of the ratio $\Omega_\phi/\Omega_m$ as a function of the
e-folding number $N=\ln a$ for $\lambda=0.001$, $\beta=1$ and appropriate initial conditions $x_1=10^{-7},~x_2=1.2\times10^{-12},~x_3=1.3,~x_4=0.99,~x_5=1.5\times10^{10}$. At $N=0$, this ratio is about $3$, and it grows as $e^{3N}$ for $N\gtrsim0$.
}
\label{fig:ratio}
\end{figure}

Unlike canonical quintessence with exponential potential, where coincidence problem is solved via an exact scaling fixed point with constant $\Omega_{\phi}/\Omega_m$, no such exact fixed point exists here for $\lambda \neq 0$. Therefore the densities ratio reported below is not a dynamical prediction. For the typical choice $\lambda=0.001,~ \beta=1~,~ Ni=-8$ with $x_2=1.2\times10^{-12}$ tuned so that the numerical integrated solution gives $\Omega_\phi(N{=}0)\approx0.75$, $\Omega_m(N{=}0)\approx0.25$, corresponding	to $\Omega_\phi/\Omega_m\approx3$ at the present. This ratio stays within [0.1,10] only for $\Delta N \sim 1-2$ around present (see Figs. \ref{fig:coincidence_final} and \ref{fig:ratio}). Changing $x2(Ni)$ by an order of magnitude shifts equality by $\Delta N \sim (1/3)\ln10$. This level of tuning is comparable to $\Lambda$ CDM and is not removed by the model. In the numerical solution $\Omega_\phi/\Omega_m$ at $N=0$ is proportional to the tuned $x_2(N_i)$, $\Omega_\phi/\Omega_m|_{N=0}\simeq2.6\times10^{12}\,x_2(N_i)$, and for $N\gtrsim0$ it grows as $e^{3N}$. It is unchanged (to better than 1\%) when $x_3(N_i)$ is varied between 1.1 and 2 or $x_1(N_i)$ between $10^{-8}$ and $10^{-5}$, but it depends on $x_4(N_i)$. No scan over $(\lambda,\beta)$ has been done.

We emphasize, however, that reproducing an $O(1)$ ratio specifically near $N=0$ still requires tuning $x_2(N_i)$ relative to the radiation and matter content. The inclusion of the potential term is essential.
Without the potential, $w_{eff}=w_kx_1+x_4/3\geq0$, so the purely kinetic model cannot accelerate. After introducing the scalar potential, however, the phase space trajectories can evolve smoothly toward a quasi-de Sitter phase under a convenient choice of initial conditions while preserving an intermediate matter era. The figure \ref{fig:coincidence_final} also emphasizes that at every point $N$, the total energy density, $\Omega_{tot}=\Omega_{\phi}+\Omega_m+\Omega_r=1$. 

\begin{figure}[ht]
\centering
\includegraphics[width=0.76\textwidth]{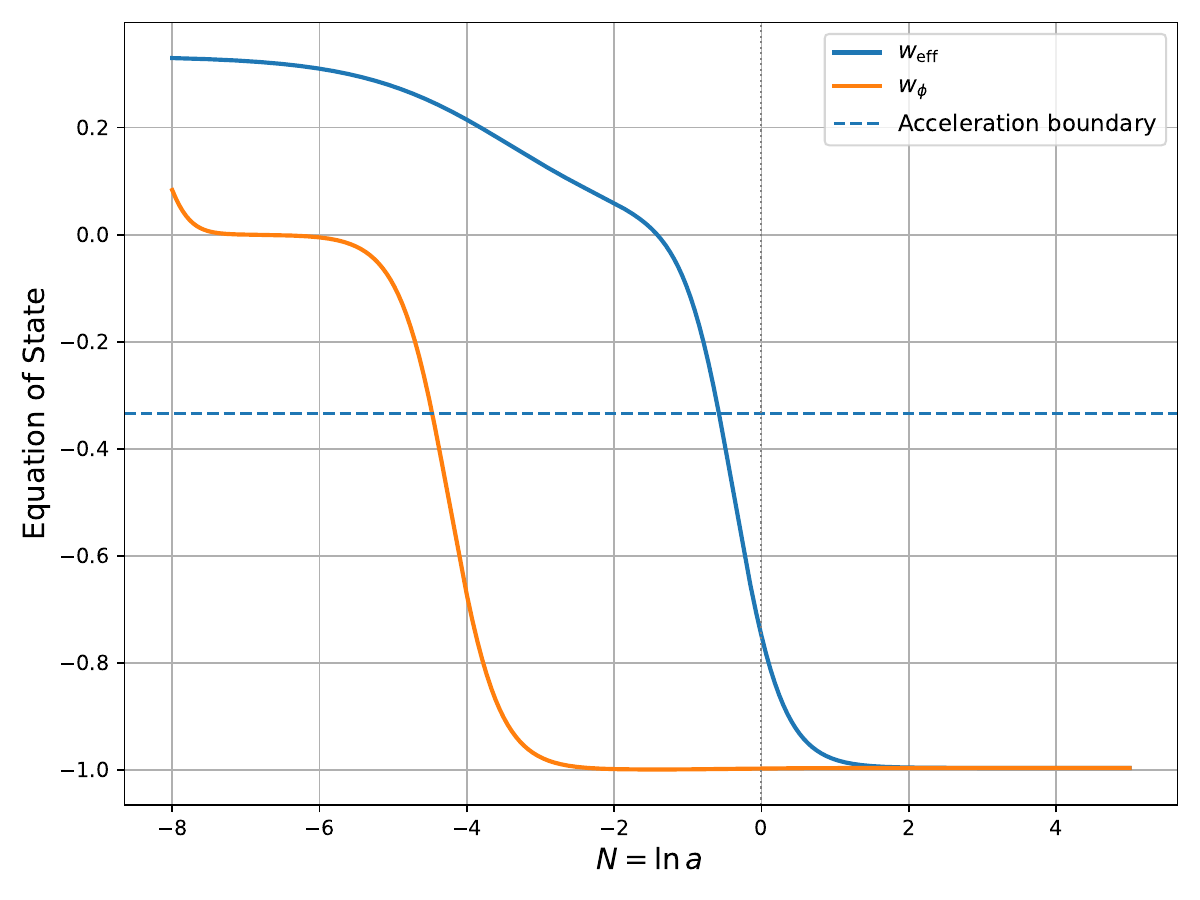}
\caption{
Evolution of the effective EoS parameter $w_{eff}$ in the superfluid-inspired cosmology for $\lambda=0.001$, $\beta=1$ and appropriate initial conditions $x_1=10^{-7},~x_2=1.2\times10^{-12},~x_3=1.3,~x_4=0.99,~x_5=1.5\times10^{10}$. The Universe evolves from radiation domination to matter domination and finally approaches a quasi-de Sitter accelerated phase with $w_{eff}\mathrel{\simeq}-1$ (which ends at $N\simeq190$).
}
\label{fig:weff_final}
\end{figure}

Figure~\ref{fig:weff_final} presents the evolution of the total effective EoS. This figure shows the late time acceleration expansion. it also confirms that the inclusion of the scalar potential is necessary for the acceleration, which is absent in the purely kinetic model.

\begin{figure}[ht]
	\centering
	\includegraphics[width=0.76\textwidth]{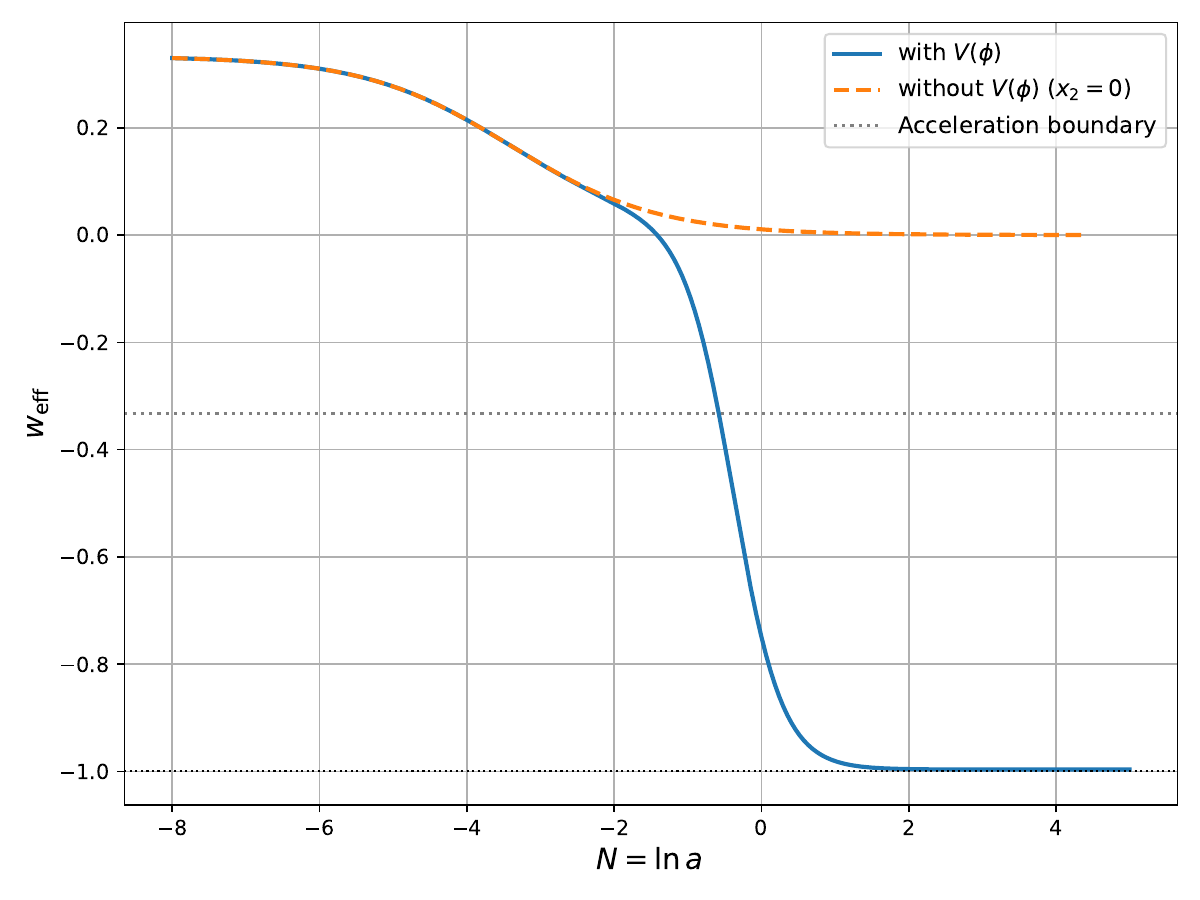}
	\caption{
		Evolution of the effective EoS parameter $w_{eff}$ in the superfluid-inspired cosmology with and without a scalar potential for $\lambda=0.001$, $\beta=1$ and appropriate initial conditions $x_1=10^{-7},~x_2=1.2\times10^{-12},~x_3=1.3,~x_4=0.99,~x_5=1.5\times10^{10}$. The Universe evolves from radiation domination to matter domination and finally approaches a quasi-de Sitter accelerated phase with $w_{eff}\mathrel{\simeq} -1$ only when a suitable scalar potential is included.}
	\label{weff0}
\end{figure}

\begin{figure}[ht]
	\centering
	\includegraphics[width=0.76\textwidth]{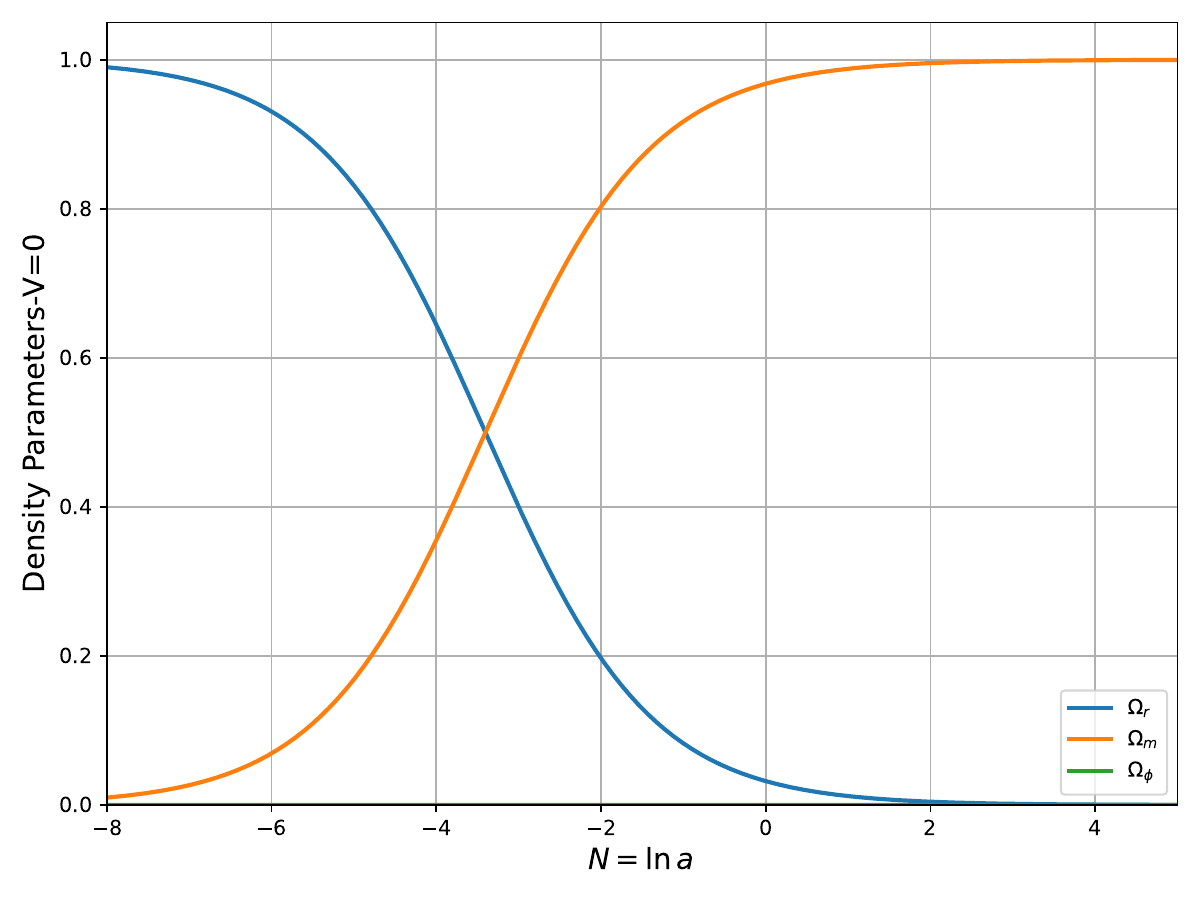}
	\caption{
		Evolution of the density parameters $\Omega_r$, $\Omega_m$, and $\Omega_\phi$ as functions of the e-folding number $N=\ln a$ in the absence of a scalar potential. Radiation dominates at early times, while matter dominates during the intermediate and late time epochs. The density parameter $\Omega_\phi$ does not grow at late times, and the cosmological coincidence problem is therefore not alleviated.
	}
	\label{coin0}
\end{figure}

In Figs.~\ref{weff0} and \ref{coin0}, the effect of the scalar potential on the evolution of $w_{eff}$ and the density parameters $\Omega_r$, $\Omega_m$, and $\Omega_\phi$ as functions of the e-folding number $N=\ln a$ is illustrated. As can be seen, in the absence of a scalar potential, the Universe cannot reach an accelerated expansion phase, and the coincidence problem is not alleviated.


\section{Sound-Speed Stability}
\label{sec:perturbations}

Although the background cosmological evolution determines the expansion history of the Universe, the perturbative behavior of the dark sector plays an equally important role in assessing the viability of the superfluid-inspired cosmology. In particular, the growth of matter perturbations, the evolution of the gravitational potentials, and the effective sound speed provide strong observational and theoretical constraints on non-canonical scalar field models \cite{Dinda:2023mad}.

In the present framework, the perturbative properties are controlled directly by the underlying $P(X)=\alpha (X-\mu)^{3/2}-V(\phi)$ structure, which differs substantially from canonical quintessence because the kinetic sector contributes non trivially to the propagation of scalar fluctuations.

For a general $P(X)$ theory \cite{Garriga:1999vw}, $S_2\propto\int d^4x\,a^3[A\,\dot{\delta\phi}^2-B(\partial_i\delta\phi)^2/a^2]$, with no-ghost $A\equiv P_{,X}+2X P_{,XX}>0$ and gradient stability $c_s^2\equiv B/A>0$ imposed separately. For $P(X)=\alpha(X-\mu)^{3/2}$,	$$P_{,X}=\frac{3}{2}\alpha\sqrt{X-\mu},\quad P_{,XX}=\frac{3\alpha}{4\sqrt{X-\mu}},\quad P_{,X}+2XP_{,XX}=\frac{3\alpha(2X-\mu)}{2\sqrt{X-\mu}}.$$	For $\alpha>0,\mu>0$ and $X>\mu$ ($x_3>1$) this is manifestly positive, so both conditions hold simultaneously in the interior, with $0<c_s^2=(X-\mu)/(2X-\mu)<1/2$.	In the limit $x_3\to1^+$, $P_{,X}\to0$ and $c_s^2\to0$ simultaneously while $P_{,XX}$ diverges. The coefficient $A$ diverges as $(x_3-1)^{-1/2}$, while $B=P_{,X}$ vanishes as $(x_3-1)^{1/2}$, so that $c_s^2\simeq x_3-1$. This is a strongly coupled limit where the $\delta\phi$ expansion requires separate care and converges only for $|\delta X|<X-\mu$, i.e. $|\delta\rho_k/\rho_k|\ll1$. Our stability claim therefore applies to interior $x_3>1$, not uniformly up to the boundary $x_3=1$ itself. At $x_3=1$ exactly, $\rho_k=0$, and only the potential energy $V(\phi)$ remains in the scalar sector.

\subsection{Effective Sound Speed} \label{soundspeed2}

In general $k$-essence theories, using Eqs. (\ref{css}) and $x_3=X/\mu$, the physical sound speed is determined by
\begin{equation}
c_s^2
=
\frac{x_3-1}{2x_3-1}.
\label{css_x3}
\end{equation}

This expression contains several important physical properties.
First, we clarify explicitly that the matter-like behavior is the limit $x_3\to1^+$, not the exact point $x_3=1$. At $x_3=1$ exactly, the kinetic energy density $\rho_k$ vanishes. So the kinetic part of the scalar sector carries no energy density there at all. It is only in approaching this value from above that $w_k\to 0$ and $c_s^2\to 0$ simultaneously while $\rho_k$ remains small but nonzero, mimicking CDM. 

\begin{figure}[ht]
\centering
\includegraphics[width=0.76\textwidth]{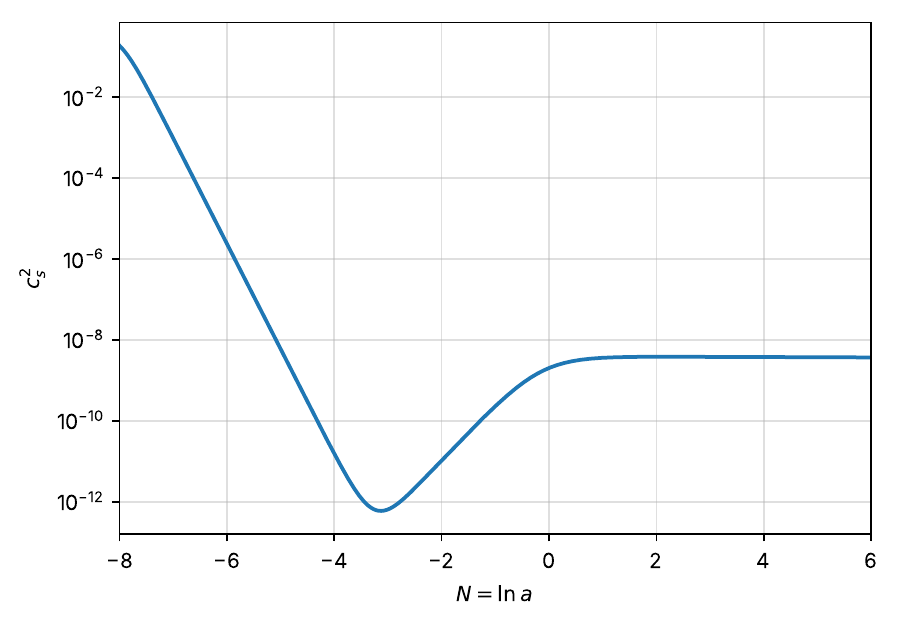}
\caption{
Evolution of the effective sound speed squared $c_s^2$ as a function of the e-folding number $N=\ln a$ for $\lambda=0.001$, $\beta=1$ and appropriate initial conditions $x_1=10^{-7},~x_2=1.2\times10^{-12},~x_3=1.3,~x_4=0.99,~x_5=1.5\times10^{10}$. It falls to about $10^{-12}$ near $N\simeq-3$, reaches a maximum of $3.9\times10^{-9}$ at $N\simeq2.2$ and then decreases in proportion to $x_5$ (logarithmic vertical axis).
}
\label{fig:cs2_final}
\end{figure}

Second, the evolution in Fig.~\ref{fig:cs2_final} follows directly the numerical $x_3(N)$. With $x_3(N_i)=1.3$,  $c_s^2(N_i)\simeq0.19$, rapidly flowing toward $x_3\to1^+$. At the point of closest approach to D, $x_3-1\simeq 3.8\times10^{-9}$, giving $c_s^2|_D\simeq 3.8\times10^{-9}$ in agreement with direct integration. On the slow manifold $c_s^2\simeq x_3-1\simeq2\lambda^2x_2^2x_5/(9\beta^2)$. Along the trajectory $c_s^2$ falls to about $10^{-12}$ near $N\simeq-3$ as $x_3\to1^+$, rises to a maximum of $3.9\times10^{-9}$ at $N\simeq2.2$ as $x_2\to1$, and then decreases in proportion to $x_5$.

Finally, the denominator in Eq.~(\ref{css_x3}) becomes singular at $x_3=\frac12$. This point represents a dynamical singular boundary in phase space and must be excluded from the physical evolution. The numerical analysis performed in this work remains entirely within the stable region $x_3 \geq 1$, where the sound speed remains positive and finite.

Figure~\ref{fig:cs2_final} shows the evolution of the effective sound speed during cosmological evolution. The sound speed stays positive and very small, $c_s^2<10^{-8}$ for $N>-5$.

\section{Illustrative Background Quantities}
\label{sec:observations}

In this section we illustrate background phenomenology for the single representative trajectory of Sec. \ref{numeric},  $\lambda=0.001,~\beta=1$ with $x_1=1\times10^{-7},~ x_2=1.2\times10^{-12},~ x_3=1.3,~ x_4=0.99,~ x_5=1.5\times10^{10}$ at $Ni=-8$. We perform no formal likelihood analysis, no parameter estimation and no fit to any data set. All numbers below are outputs of that tuned solution, not observational constraints. Comparison with DESI, Planck, supernovae and growth data is discussed only as motivation. Qualitative features should not be read as quantitative consistency with data.

Unlike $\Lambda$CDM, the present framework exhibits a dynamical DE sector emerging directly from the underlying $P(X,\phi)$ structure rather than from an imposed cosmological constant.

We know that the cosmological expansion is governed by the Friedmann equation
\begin{equation}
H^2(z)
=
H_0^2
\left[
\Omega_{r0}(1+z)^4
+
\Omega_{m0}(1+z)^3
+
\Omega_{\phi}(z)
\right],
\label{Hzobs}
\end{equation}
where any energy densities evolves according to the numerical solution of Eqs. (\ref{x1prime})-(\ref{x5prime}), used throughout Sec. \ref{sec:dynamical}. The EoS is determined dynamically from the superfluid-inspired kinetic structure,
\begin{equation}
w_\phi
=
\frac{
\alpha (X-\mu)^{3/2}-V(\phi)
}{
\alpha (X-\mu)^{1/2}(2X+\mu)+V(\phi)
}.
\end{equation}

This evolution differs fundamentally from the standard cosmological constant scenario where $w=-1$ at all times.
At early cosmological epochs $\Omega_{\phi}\simeq 0$ in this solution, so that radiation and matter dominated epochs are present. We make no claim about consistency with CMB observations or structure formation, since the radiation content of the run is not calibrated (Sec.~\ref{numeric}).

As the Universe expands, the scalar potential gradually becomes dominant and drives accelerated expansion, $w_\phi\mathrel{\simeq} -1$. The resulting cosmology therefore interpolates naturally between radiation domination, matter domination and finally a late time DE acceleration of finite duration. In Fig.\ref{fig:weff_final} this fact is shown in the evolution of $w_{eff}$.
This transition emerges dynamically from the underlying $k$-essence structure without imposing phenomenological parameterization.

For this illustrative choice, the integration yields $\Omega_{m0}\sim 0.25,~ \Omega_{\phi0}\sim 0.75,~ w_{eff(N=0)}\sim -0.75$, $\Omega_{r0}\simeq8\times10^{-3}$ (radiation-matter equality at $z\simeq29$, since the initial radiation fraction is not calibrated). These values are numerically near the canonical $\Lambda$CDM budget by construction, because $x_2(Ni)$ was tuned to place matter-DE equality near $N\sim 0$ (Secs. \ref{numeric}, \ref{sec.coincidence}). This proximity does not establish consistency with observations. The $w_{eff}>-1/3 \rightarrow w_{eff}\simeq -1$ transition in Fig. \ref{fig:weff_final} occurs over $\Delta N \sim 2$ centered near $N\sim -0.5$ for this trajectory only, so that its location and rapidity change with various values $x_2(Ni)$ and ($\lambda,~\beta$) which were not scanned.

BAO measurements from DESI \cite{DESI:2024hhd,DESI:2024mwx} probe $H(z)$ and $D_A(z)$ and motivate tests of evolving DE beyond a cosmological constant. We do not test the present model against DESI here. In particular, recent DESI reconstructions allow a phantom-divide crossing \cite{DESI:2025zgx}, whereas the ghost-free branch studied here satisfies $w_{eff} \geq-1$ identically and cannot reproduce such a crossing. Whether the non-phantom dynamics with $c_s^2 \sim 1\times 10^{-9}$ and $w_{\phi}\rightarrow -1$ is quantitatively allowed will require a dedicated statistical analysis of $H(z),~ D_A(z),~ w(z)$ and f-$\sigma_8$ with full Boltzmann treatment, which is beyond the scope of this work \cite{Unnikrishnan:2012zu}. Statements about high-z proximity to $\Lambda$CDM and about clustering ($c_s^2 \rightarrow 0^+$ from $x_3(N)\rightarrow 1^+$, Fig. \ref{fig:cs2_final}) should therefore be read as model features to be confronted with data in future work, not as demonstrated viability. In particular we make no claim here about $H_0$ or $\sigma_8$ tensions. 

A feature of the superfluid-inspired cosmology is that for $X\rightarrow\mu$ the kinetic sector behaves approximately as pressureless matter. Indeed, for $X\rightarrow\mu$, the sound speed approaches $c_s^2\rightarrow0$ so that pressure support is negligible.
The quantitative sound speed result derived in Sec. \ref{soundspeed2} provides a further model specific observational handle. Unlike canonical quintessence, where the sound speed of the scalar field perturbations is typically $c_s^2=1$ and the field therefore does not cluster on sub-horizon scales, the superfluid-inspired sector considered here retains an extremely small but nonzero sound speed.  Because this quantity decreases further as $x_5$ decreases at late time, pressure does not smooth the scalar perturbations. Their gravitational effect is weighted by $(1+w_\phi)\rho_\phi\simeq\rho_k$, which is only $3.6\times10^{-3}$ of the total density on the slow manifold, so a quantitative statement requires a dedicated perturbation analysis. This distinctive behavior could in principle be probed through
redshift-space distortion and growth-rate ($f\sigma_8$) measurements, which are sensitive to whether the DE component participates in structure formation.

As a final point, it is worth discussing the crossing of the phantom divide and the absence of ghost-like Behavior. In several models of dynamical DE, reconstructions the best fit trajectory is phantom-like ($w<-1$) at moderate redshift, crossing to $w>-1$ near the present epoch \cite{DESI:2025zgx}. It is a
long established result that a single, minimally coupled non canonical
scalar field with a kinetic structure of fixed sign cannot smoothly cross the phantom divide without developing a ghost instability exactly at the crossing point \cite{Vikman:2004dc}.  

The present framework provides a direct model specific illustration of
this general obstruction rather than an exception to it. As shown in
Sec.~\ref{numeric} and fig \ref{fig:weff_final}, the parameter $w_{eff}\ge-1$ identically throughout the entire physical phase space. Indeed $\rho+p=2XP_{,X}+\rho_m+\frac43\rho_r\geq0$ for $X\geq\mu$ (the potential cancels), so $\epsilon=(\rho+p)/(2H^2)\geq0$. The equality $w_{eff}=-1$ is approached but never reached. The model as constructed is therefore manifestly non-phantom.
Since $(X-\mu)^{3/2}$ is not real for $X<\mu$, the model is not defined there, and any extension into $X<\mu$ would require a different kinetic function. We therefore conclude that the present single field superfluid-inspired framework can not account for an evolving phantom divide crossing.

\section{Conclusion}
\label{sec:conclusion}
The superfluid-inspired dark sector cosmology within the framework of non-canonical $k$-essence scalar field theory was investigated. Starting from an effective Lagrangian containing a purely kinetic term and a scalar potential, the cosmological dynamics of the model using autonomous dynamical system techniques, Jacobian stability analysis, perturbation theory, and observational implications were studied.
The main objective of the present work was to investigate whether a superfluid-inspired effective fluid can simultaneously reproduce radiation domination, matter-like clustering behavior and late time accelerated expansion.
A central result of the analysis is that the inclusion of a scalar potential $V(\phi)$ is essential for obtaining a physically viable cosmological evolution. Without the potential, $w_{eff}=w_kx_1+x_4/3\geq0$, so the purely kinetic model cannot accelerate. After introducing an exponential type potential, the cosmological dynamics changed significantly. In particular, in this model, the scalar potential generated an attracting quasi-de Sitter slow manifold of finite duration and allowed the system to evolve from radiation domination toward matter domination and finally into the quasi-de Sitter regime.
The linear analysis showed that the radiation and matter dominated solutions are saddles. The scalar field dominated accelerating solution is an attracting quasi-de Sitter slow manifold of finite duration: for the parameters used the accelerating phase ends at $N\simeq190$.

Strictly, the accelerating point $D$ is not an exact fixed point of the closed autonomous system for $\lambda\neq0$. The coordinates and eigenvalues quoted for $D$ are obtained at the numerically located point of closest approach to $w_{eff}=-1$ rather than at an algebraic solution. Likewise, the insensitivity to initial conditions
demonstrated in Fig. \ref{fig:phase_space_final}, holds for the early kinetic state of the field at fixed dark energy content $x_2(N_i)$, not for the initial DE scale itself, which was tuned rather than scanned.

Along the tuned trajectory, the model exhibits a transient epoch with $\Omega_{\phi}/\Omega_m \sim O(1)$ near $N=0$. Late time convergence to the quasi-de Sitter regime 'D' is found insensitive to kinetic ICs. $x_1(Ni),~ x_3(Ni)$ at fixed $x_2(Ni)$ for the explored parameters, but the timing of equality remains sensitive to $x_2(Ni)$. In absence of a scaling solution, we do not claim a generic resolution of coincidence. 

It was also shown that the ghost free branch of this model ($X>\mu$) satisfies $w_{eff}\ge-1$ identically throughout the entire physical phase space. This means the model is manifestly non-phantom and consistent with the general no-go theorem for single ghost free scalar fields. The perturbative analysis also revealed several important features. The ghost and gradient stability conditions hold for $X>\mu$; the boundary $X\to\mu^{+}$ is degenerate and our analysis is restricted to the interior.

Overall, the superfluid-inspired $k$-essence framework studied here provides a consistent and phenomenologically promising cosmological scenario for the background expansion history. The growth of cosmic structure is not computed in this work. Although the present analysis of cosmological observation  remains qualitative, these properties strongly motivate future detailed statistical investigations.

\section*{Declarations:}

\subsection*{Funding}
This research received no external funding.

\subsection*{Conflict of interest}
The author declares that there is no conflict of interest.

\subsection*{Data Availability}
No datasets were generated or analyzed during the current study.

\subsection*{ AI Assist}
During the preparation of this work, the author used AI Claude in order to improve the linguistic clarity, grammar, and stylistic fluency of the English text. After using this tool, the author reviewed and edited the content as needed and takes full responsibility for the content of the publication. 

\bibliography{kessenceref}

\end{document}